\documentclass[reprint,aps,pra,superscriptaddress,nofootinbib,floatfix]{revtex4-2}

\usepackage[T1]{fontenc}
\usepackage{newtxtext,newtxmath}
\usepackage{amsmath,mathtools}
\usepackage{dsfont}
\usepackage{booktabs}
\usepackage{graphicx}
\usepackage{tikz}
\usetikzlibrary{arrows.meta,positioning}
\usepackage{pgfplots}
\pgfplotsset{compat=1.18}
\usepackage[colorlinks=true,linkcolor=blue!50!black,citecolor=blue!50!black,urlcolor=blue!50!black]{hyperref}

\newcommand{\pauli}[1]{\mathrm{#1}}
\newcommand{\entry}[2]{c[\pauli{#1},\pauli{#2}]}
\newcommand{\Tm}[2]{T(#1\pauli{#2})}
\newcommand{\Zw}{\mathbb{Z}[\omega]}
\newcommand{\Zr}{\mathbb{Z}[\sqrt2]}
\newcommand{\fcol}{f_{\mathrm{col}}}
\newcommand{\gconj}[1]{{#1}^{\bullet}}
\newcommand{\st}{\Phi} % the 4x2 protocol state; the letter X stays the Pauli operator

\definecolor{accent}{RGB}{37,99,235}
\definecolor{quiet}{RGB}{110,110,110}

\begin{document}

\title{Repeat-until-success for arbitrary single-qubit unitary synthesis with Clifford$+T$}

\author{Christoph Fleckenstein}
\email{c.fleckenstein@parityqc.com}
\affiliation{Parity Quantum Computing GmbH}

\author{Enrique Naranjo-Bejarano}
\affiliation{Parity Quantum Computing GmbH}
\affiliation{Institute for Theoretical Physics, University of Innsbruck, Austria}

\author{Wolfgang Lechner}
\affiliation{Parity Quantum Computing GmbH}
\affiliation{Institute for Theoretical Physics, University of Innsbruck, Austria}

\date{\today}

\begin{abstract}
Repeat-until-success circuits and circuits with fallback approximate single-qubit gates with fewer $T$ gates than ancilla-free Clifford$+T$ circuits, but existing protocols approximate $z$ rotations, so a general unitary needs three of them. We compile an arbitrary single-qubit unitary directly into one two-qubit repeat-until-success circuit with a single ancilla. Because the success probability does not have to be 1, candidate solutions no longer need unit norm, which enlarges the search region compared with deterministic synthesis. This halves the $T$-count per bit of precision: one attempt scales as $1.55\log_2(1/\varepsilon)$ for precision $\varepsilon$, against $3\log_2(1/\varepsilon)$ for deterministic synthesis. With retries after failures or a deterministic fallback, the prefactor grows only mildly, to 1.57. Mixing protocols halves the cost once more, to $0.77\log_2(1/\varepsilon)$.
\end{abstract}

\maketitle

%---------------------------------------------------------------------------
\section{Introduction}
\label{sec:intro}

Fault-tolerant quantum computers rely on a small discrete set of gates as a basis to implement arbitrary unitary operations. Typically, this includes Clifford operations complemented with one non-Clifford gate. The most common combination is Clifford$ + T$, where the non-Clifford $T$ gate supplies a rotation by $\pi/4$. The creation of $T$ gates by means of distillation~\cite{bk2005,litinski2019} or cultivation~\cite{chamberland2020,gidney2024cultivation} comes with a significant resource overhead hence fault-tolerant compilers focus on minimizing the number of $T$ gates. Thereby, one important subroutine is single-qubit unitary synthesis. Most algorithms need single-qubit gates, such as rotations by arbitrary angles, that no Clifford$+T$ circuit implements exactly. Each must be approximated to a precision $\varepsilon$, and these approximations can dominate the $T$-count.

Number theory has been shown to be extremely useful as a mathematical frame for unitary synthesis~\cite{kmm2013, gs2013, selinger2015,rs2016}.
A single-qubit unitary can be represented by a Clifford$+T$ circuit exactly when its entries lie in the ring $\mathbb{Z}[1/\sqrt2, i]$, and the circuit can then be synthesised efficiently~\cite{kmm2013}. Approximate synthesis thus becomes a search for lattice points near the target, completed to a unitary by solving a norm equation~\cite{selinger2015,rs2016,kbry2015}. For $z$ rotations this gives $T$-optimal ancilla-free circuits with $3\log_2(1/\varepsilon) + O(\log\log(1/\varepsilon))$ $T$ gates~\cite{rs2016}. 
Written as three $z$ rotations, a general unitary costs three times as much~\cite{hxt2026}. Approximated directly, it again costs only $3\log_2(1/\varepsilon)$, which is optimal for ancilla-free Clifford$+T$ circuits~\cite{msa2025}. There are two ways to reduce the cost further. The first is a finer gate set, such as Clifford$+\sqrt{T}$~\cite{weiden2026,quicksynth}. The second, which we follow here, keeps Clifford$+T$ but adds ancillas and measurements. The circuit then no longer has to implement the target in every run: it is enough that it succeeds with sufficient probability and that a failure can be corrected. Repeat-until-success (RUS) circuits exploit this freedom~\cite{ps2014}. A RUS circuit acts on the data qubit and an ancilla and then measures the ancilla. One outcome applies the target up to $\varepsilon$; the other applies a known gate, which the next attempt undoes.
Efficient RUS synthesis reaches an expected $T$-count of $1.15\log_2(1/\varepsilon)$ for $z$ rotations~\cite{brs2015prl}, and circuits with fallback, which finish with a deterministic circuit after a failed attempt, reach $\log_2(1/\varepsilon) + O(\log\log(1/\varepsilon))$~\cite{brs2015}. For arbitrary unitaries, a search over small RUS circuits reached about $2.4\log_2(1/\varepsilon)$, but only for a small range of $\varepsilon$~\cite{ps2014}.
Mixing unitaries at random makes the error incoherent and halves the $T$-count~\cite{hastings2016,campbell2017,akibue2024}, to $1.5\log_2(1/\varepsilon)$ for general unitaries without ancillas~\cite{msa2025}. Combined with fallback it gives $0.5\log_2(1/\varepsilon)$ for $z$ rotations~\cite{klmpp2023}, which catalyst states reduce to about $0.29\log_2(1/\varepsilon)$~\cite{motlagh2026}. A general unitary needs three such rotations, or two and a cheaper magnitude approximation~\cite{klmpp2023}.

Practical RUS circuits designed directly for non-axial unitaries were noted as an open problem~\cite{brs2015prl}. Kliuchnikov, Brachter, and da Silva recently outlined such an approximation using ancillas and noted that its cost scaling can only be found numerically~\cite{kbs2026}. What remains is to find a $T$-efficient two-qubit circuit so that measurement on the ancilla projects the state with high probability close to the target. 

In this work we implement and benchmark such a compilation algorithm for Clifford$+T$ with one ancilla. Its key observation is geometric: in the deterministic unitary synthesis the lattice search enumerates all points in an ellipsoid wrapping a thin spherical cap. Instead, in the ancilla approach with a success probability bounded by $p_\mathrm{min} < 1$, the target region becomes a solid cone. This halves the $T$-count of the solution. To obtain it we use exact synthesis over a family of two-qubit rotations about ten two-qubit Pauli operators, which are those that are odd under time-reversal symmetry on the data qubit.
Each attempt of the RUS circuit needs 1.55 $T$ gates per bit of precision, against 3 for deterministic synthesis of the same targets. With retries or a deterministic fallback, the expected $T$-count grows by 1.57 per bit. 
Thus, without catalyst states, our RUS protocol needs roughly half the $T$ gates of the best protocols that decompose the unitary into diagonal rotations.

%---------------------------------------------------------------------------
\section{Time-reversal-symmetric RUS circuits}
\label{sec:protocol}

A RUS protocol for a single-qubit gate $V$ applies a two-qubit Clifford$+T$ circuit $W$ to the data and the ancilla prepared in $|0\rangle$, and then measures the ancilla. Outcome 0, with probability $p$, leaves a gate $G$ close to $V$ on the data. Outcome 1 leaves a known gate $F$, and the next attempt targets $VF^\dagger$ (so that upon success the overall outcome is $V$ again). One attempt costs the $T$-count $n_T$ of $W$, and the total expected cost is roughly $n_T/p$.

With $\omega = e^{i\pi/4}$, numbers in the ring $\Zw$ have the form $n_0 + n_1\omega + n_2\omega^2 + n_3\omega^3$ and numbers in the ring $\Zr$ take the form $m + n\sqrt2$, with integers $n_i$, $m$, $n$. We denote the ancilla as the first qubit: for example, the Pauli operator $\pauli{XZ}$ denotes $X$ applied to the ancilla and $Z$ applied to the data.

We build $W$ in three stages: (i) A lattice search finds a scale $K$ and $a, b \in \Zw$ such that the gate proportional to $\begin{psmallmatrix} a & -b^* \\ b & a^* \end{psmallmatrix}$ lies within $\varepsilon$ of $V$ up to a Clifford gate (Sec.~\ref{sec:lattice}). (ii) A completion chooses $c \in \Zw$ and solves a norm equation for $d$, so that $|a|^2+|b|^2+|c|^2+|d|^2 = 2^K$. (iii) An exact synthesis finds a circuit whose first column is $(a,b,c,d)/\sqrt2^K$ (Sec.~\ref{sec:synthesis}).

Every SU(2) matrix is fixed by its first column with entries $(v_1, v_2)$ and so by the unit 4-vector $v = (\mathrm{Re}(v_1), \mathrm{Im}(v_1), \mathrm{Re}(v_2), \mathrm{Im}(v_2))$. For two such matrices $\tfrac12\,\mathrm{tr}(V^\dagger G)$ is the scalar product of their 4-vectors, so the distance between $G$ and $V$ is the sine of the angle between them and $G$ is close to $V$ when its 4-vector is nearly parallel to $v$. The goal therefore is to choose a single column $(a,b)$ and have the success gate $G \propto \begin{psmallmatrix} a & -b^* \\ b & a^* \end{psmallmatrix}$, whatever the rest of the circuit is. The $2\times2$ matrices of this form are exactly those that commute with the time-reversal operator of a spin $\tfrac12$, $\tau = -iY\kappa$
\begin{equation}
\tau G \tau^{-1} = G ,
\end{equation}
where $\kappa$ is complex conjugation. Time reversal flips the spin operators, $\tau\sigma\tau^{-1} = -\sigma$ for $\sigma = X, Y, Z$, but it also maps $i \to -i$, hence a rotation $\exp(-i\theta\,\hat n\cdot\vec\sigma)$ commutes with $\tau$. In the larger space of ancilla and data qubit, this symmetry then becomes $\Theta = -i(I\otimes Y)\kappa$ and $W$ has to satisfy $\Theta W \Theta^{-1} = W$ to ensure that $G$ is proportional to an SU(2) matrix. 
Since the ancilla starts in $|0\rangle$, only the columns $W|00\rangle$ and $W|01\rangle$ matter. The input $|01\rangle = \Theta|00\rangle$ is the time-reversed partner of $|00\rangle$, and $W$ commutes with $\Theta$, so $W|01\rangle$ is the time-reversed partner of $W|00\rangle$, like a Kramers pair. If we choose $W\vert 00\rangle = (a,b,c,d)^T/\sqrt2^K$, then it follows that $W\vert 01\rangle = W\Theta\vert 00\rangle = \Theta W\vert 00\rangle = (-b^*, a^*, -d^*, c^*)^T/\sqrt2^K$ (using the basis $|00\rangle, |01\rangle, |10\rangle, |11\rangle$). Hence, it follows
\begin{equation}
\st = W(|0\rangle\otimes \mathds{1}) = \frac{1}{\sqrt2^{K}}
\begin{pmatrix} a & -b^* \\ b & a^* \\ c & -d^* \\ d & c^* \end{pmatrix}.
\label{eq:state}
\end{equation}
So one column fixes the protocol, and the success block is always proportional to a unitary: outcome 0 applies $G \propto \begin{psmallmatrix} a & -b^* \\ b & a^* \end{psmallmatrix}$ with probability
\begin{equation}
p = \frac{|a|^2 + |b|^2}{2^K},
\label{eq:p}
\end{equation}
and the lower block gives $F$ in the same way.

If we restrict $W$ to products of two-qubit Pauli rotations $\exp(-i\theta Q)$ with $\theta \in \{\pm\pi/8, \pm\pi/4\}$, $Q$ has to be odd under $\Theta$ so that $W$ commutes with $\Theta$. This allows exactly ten two-qubit Pauli operators
\begin{equation}
Q \in \{\pauli{IX}, \pauli{IY}, \pauli{IZ}, \pauli{XX}, \pauli{XY}, \pauli{XZ}, \pauli{ZX}, \pauli{ZY}, \pauli{ZZ}, \pauli{YI}\}.
\label{eq:family}
\end{equation}
A rotation $\exp(-i\theta Q)$ turns the Pauli frame by $2\theta$. A rotation with $\theta =\pi/8$ is a \emph{$T$ move} $\Tm{\pm}{Q}$ and costs exactly one $T$ gate; a rotation with $\theta =\pi/4$ is a \emph{Clifford move} and costs none. Each move becomes a rotation about $Z$ conjugated by single-qubit Cliffords and a CNOT. For example, with the ancilla $a$ and the data $d$, $\Tm{+}{XZ}$ becomes $H(a)$, $CNOT(d\to a)$, $T(a)$, $CNOT(d\to a)$, $H(a)$. So every $T$ move contains exactly one $T$ or $T^\dagger$.

%---------------------------------------------------------------------------
\section{Lattice search: a cone instead of a cap}
\label{sec:lattice}
Let us define the real 4-vector $u = (\mathrm{Re}\,a, \mathrm{Im}\,a, \mathrm{Re}\,b, \mathrm{Im}\,b)$ of $G$. Since SU(2) is the unit 3-sphere, the direction of $u$ is the success gate $G$, and its length gives the success probability, $|u|^2 = pR^2$ where $R=\sqrt{2}^K$ and $p$ given in Eq.~\eqref{eq:p}. The distance between $G$ and $V$, the sine of the angle between $u$ and $v$, is at most $\varepsilon$ when $u\cdot v > 0$ and
\begin{equation}
|u - s\,v| \le \varepsilon\,|u|,
\label{eq:conecond}
\end{equation}
where $s = u\cdot v$. This condition constrains only the direction of $u$.

\begin{figure}[tbp]
\centering
\includegraphics[width=\columnwidth]{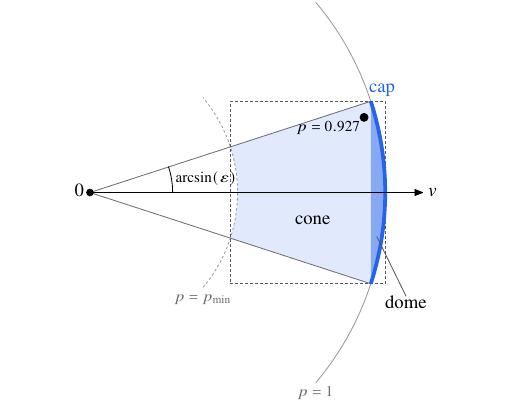}
\caption{Cross section of the search region through the target direction $v$, with the angle $\arcsin\varepsilon$ exaggerated. Deterministic synthesis needs a lattice point on the cap (thick arc, $p = 1$) and walks the dome beneath it (dark), of depth about $\varepsilon^2 R/2$. The RUS search accepts the whole shaded cone between $p = p_{\min}$ (drawn for $p_{\min} = 1/4$) and $p = 1$. In four dimensions each of the three directions across $v$ contributes a factor $\varepsilon$ to the volumes. The dashed rectangle is the cylinder enclosed by the enumeration ellipsoid; the dot is a point for the first benchmark target at $\varepsilon = 0.1$.}
\label{fig:cone}
\end{figure}

Without an ancilla, $p = 1$ and $u$ must lie on the sphere $|u| = R$. In this case, Eq.~\eqref{eq:conecond} selects a cap of angular radius $\arcsin(\varepsilon)$ (Fig.~\ref{fig:cone}). Lattice enumeration lists the points of solid bodies, so deterministic synthesis walks the dome beneath the cap with a depth $\varepsilon^2R/2$ and a volume $\propto \varepsilon^5R^4$, and keeps only the points of exact norm $|a|^2 + |b|^2 = 2^K$~\cite{rs2016, msa2025}. In the RUS approach, the length of $u$ is free: the completion absorbs the rest of the norm, $|c|^2 + |d|^2 = 2^K - |a|^2 - |b|^2$, and the measurement turns it into the failure branch. Every $u$ with $\sqrt{p_{\min}}\,R \le |u| \le R$ that satisfies Eq.~\eqref{eq:conecond} is admissible. This is a solid cone of depth $R(1 - \sqrt{p_{\min}})$, whose top face is the cap. Its volume scales as $\varepsilon^3R^4$, and every lattice point in it is a candidate.

The Galois conjugation $\omega \mapsto \omega^3$ maps $\sqrt2$ to $-\sqrt2$ and gives each point a conjugate vector $\gconj{u}$. A completion requires $\xi = 2^K - |a|^2 - |b|^2$ to be a sum of two norms, so its conjugate must be non-negative as well: $|\gconj{u}| \le R$. This condition is important to make the search finite. At the identity place alone the numbers of $\Zw$ are dense. The Minkowski embedding solves this by mapping the eight integers of $(a,b)$ into the space of $(u, \gconj{u})$ so that each input vector $(a, b)$ is mapped to a lattice point in $\mathbb{R}^8$. The search body is then given by the cone times the ball.

\subsection{Point counts and scaling estimates}
The lattice $\Zw^2$ has one point per volume 16 in $\mathbb{R}^8$, and each body in $\mathbb{R}^8$ is a region of $u$ times the ball $|\gconj{u}| \le R$, of volume $\pi^2R^4/2$. To leading order in $\varepsilon$, the directions within $\arcsin\varepsilon$ of $v$ cover the area $\Omega = \tfrac{4\pi}{3}\varepsilon^3$ of the unit 3-sphere. Thus, the cone has a volume $\Omega\int_{\sqrt{p_{\min}}R}^{R} r^3\,dr = \tfrac{\pi}{3}(1-p_{\min}^2)\,\varepsilon^3R^4$. Combined with the ball, the corresponding form holds about
\begin{equation}
N_{\mathrm{cone}} \approx \frac{\pi^3}{96}\,(1 - p_{\min}^2)\,\varepsilon^3\, R^8
\label{eq:ncone}
\end{equation}
lattice points. A similar calculation gives about
\begin{equation}
    N_{\mathrm{dome}} \approx \frac{\pi^3}{120}\,\varepsilon^5\, R^8
\label{eq:ndome}
\end{equation}
lattice points for the dome. Points can be sorted in classes separated by their norms $\eta = |a|^2 + |b|^2 \in \Zr$ and the conjugates $\gconj{\eta}$. In the dome, $\eta$ lies in a window of width $\varepsilon^2R^2$ and $\gconj{\eta} \in [0, R^2]$. The norms form a lattice on their own and the corresponding Minkowski embedding defines a linear map  $(m,n) \rightarrow (\eta, \gconj{\eta})$ with a determinant $-2\sqrt{2}$. Hence, the points of the dome spread over about $\varepsilon^2R^4/(2\sqrt2)$ norm values. All the points on the cap share the same norm, $\eta = \gconj{\eta} = 2^K$. Hence, assuming a uniform distribution of norms, the number of points on the cap can be estimated with
\begin{equation}
N_{\mathrm{cap}} \sim \frac{2\sqrt{2} N_{\mathrm{dome}}}{\varepsilon^2R^4} \sim \frac{\pi^3\sqrt{2}}{60}\,\varepsilon^3\,R^4.
\label{eq:ncap}
\end{equation}
In practice, due to geometry and arithmetic, the distribution of norms is not uniform and the cap holds up to a factor of 3 more points than Eq.~\eqref{eq:ncap} suggests. 

Eq.~\eqref{eq:ncap} is an estimate of the number of solutions with fixed norm. In the cone, the norm is not fixed and all the points are admissible solutions. Comparing Eqs.~\eqref{eq:ncone} and \eqref{eq:ncap}, the cone holds of order $R^4=2^{2K}$ more points than the cap at every precision $\varepsilon$. 

The first solutions appear where the point count reaches about one. A simple calculation using Eq.~\eqref{eq:ncap} and Eq.~\eqref{eq:ncone} yields $K \approx \tfrac32\log_2(1/\varepsilon)$ for the cap and $K \approx \tfrac34\log_2(1/\varepsilon)$ for the cone. The scale $K$ is directly related to the $T$-count via $n_T \approx 2K$ (Sec.~\ref{sec:table}). Thus, the cone halves the $T$-count per bit of precision.

\subsection{Lattice enumeration}
The cone lies in a cylinder along $v$, with $s_0R \le s \le R$, $s_0 = \sqrt{p_{\min}(1-\varepsilon^2)}$, and $|u - sv| \le \varepsilon R$. Lattice enumeration~\cite{fp1985} walks the smallest ellipsoid of weighted-sum form that contains the cylinder and the ball $\vert \gconj{u}\vert \leq R $,
\begin{equation}
\Big(\frac{s - lR}{hR}\Big)^2 + 3\,\frac{|u - s v|^2}{(\varepsilon R)^2} + 4\,\frac{|\gconj{u}|^2}{R^2} \le 8,
\label{eq:ellipsoid}
\end{equation}
where $l = (1+s_0)/2$ is the center of the cylinder and $2h = (1-s_0)$ its height. Eq.~\eqref{eq:ellipsoid} is an ellipsoid which encapsulates the target region but contains many lattice points that fall outside of the cone. For each candidate solution we test Eq.~\eqref{eq:conecond}, $p \ge p_{\min}$ in double-double precision, and $|\gconj{u}| \le R$ exactly. In practice, after Lenstra--Lenstra--Lov\'asz (LLL) reduction~\cite{lll1982}, with $p_{\min}=0.9$ only about $20\%$ of all enumerated points are kept.
Clifford gates are cheap, which is why we apply one enumeration for each of the 24 bodies around the Clifford images $C^\dagger V$ of the target. The first scale $K$ with any solution typically only holds a few solutions and it is likely that better solutions can be obtained at a higher scale. Thus, we continue the search at one higher scale and rank all obtained points by $f_{\mathrm{col}}/p$ where $f_\mathrm{col}$ is the denominator exponent of the respective solution before completion (which serves as a lower bound for the $T$-count).

\subsection{Norm completion}

\label{sec:completion}
A column $(a,b)$ at scale $K$ leaves $\xi = 2^K - |a|^2 - |b|^2 \in \Zr$, and a completion needs $c, d \in \Zw$ with $|c|^2 + |d|^2 = \xi$. The lattice search ensures that $\xi$ and its conjugate $\gconj{\xi}$ are non-negative. We find completions in two steps.

First, we pick $c$ with $|c|^2 \le \xi$ and $|\gconj{c}|^2 \le \gconj{\xi}$: a lattice point in a product of two disks, which holds about $\pi^2\xi\gconj{\xi}/4$ points. Second, we solve the norm equation $|d|^2 = \eta$ with $\eta = \xi - |c|^2$, as deterministic synthesis does~\cite{rs2016}. Many values of $c$ give no solution, so we allow up to 40 draws of $c$ per completion. A pseudo-random generator with a fixed seed orders the draws, so a run is reproducible.

Each completion is a different protocol state. It fixes the failure gate $F$ and the overall denominator exponent $f \ge \fcol$ which bounds the $T$-count. Note that different completions of one column can need different $T$-counts.

%---------------------------------------------------------------------------
\section{Exact synthesis}
\label{sec:synthesis}
General multi-qubit exact synthesis~\cite{gs2013} does not minimise the $T$-count, and algorithms that provably do take exponential time in the $T$-count~\cite{gkmr2014}. To our knowledge, an efficient optimal two-qubit synthesis algorithm is only known for the Clifford$+CS$ gate set~\cite{grt2021}. For Clifford$+T$, a fast two-qubit algorithm stays within a factor of ten of the minimum $T$-count~\cite{li2023}, and exact optima have been tabulated for small $T$-counts~\cite{glaudell2026}.

For a single qubit, the denominator exponent of the Bloch rotation matrix, as a power of $\sqrt2$, equals the $T$-count~\cite{gkmr2014}, and greedy synthesis is optimal~\cite{kmm2013}. For two qubits, the analogous exponent $f$ is only a lower bound. A search for the optimal circuit has to rule out every $T$-count from $f$ up to the minimum, so its cost grows quickly with the gap $T - f$. For a given unitary, this gap is fixed.
Our task leaves more freedom. Only $(a,b)$ is prescribed, and each completion $(c,d)$ gives a different protocol state with its own $f$ and its own $T$-count. We can therefore skip the hard cases and look for a completion whose $T$-count reaches $f$. For such a state the search is fast, and its circuit is $T$-optimal. The exponent $f$ is read off from the Pauli transfer matrix of the protocol state, the analogue of the Bloch rotation matrix.

\subsection{The Pauli transfer matrix}
\label{sec:table}
We describe $\st$ by real numbers that do not depend on its global phase, as a single-qubit gate $U$ is described by its Bloch rotation $R_{ab} = \tfrac12\,\mathrm{tr}(\sigma_a U\sigma_b U^\dagger)$. For $\st$, which maps one qubit to two, the analogue is the Pauli transfer matrix (PTM) of $\rho \mapsto \st\rho\st^\dagger$,
\begin{equation}
c[P,\sigma] = \tfrac12\,\mathrm{tr}\!\left(P\, \st\sigma \st^\dagger\right)
\label{eq:table}
\end{equation}
with $P$ a two-qubit Pauli and $\sigma \in \{I, X, Y, Z\}$ a single-qubit Pauli. 
For a given state $\rho = \vert 0\rangle \langle 0\vert \otimes \rho(r)$ with $\rho(r) = (\mathds{1} + r_X X + r_Y Y + r_Z Z)/2$ we obtain
\begin{equation}
\langle P\rangle = c[P,\mathds{1}] + \sum_{\sigma = X,Y,Z} c[P,\sigma]\, r_\sigma.
\label{eq:response}
\end{equation}
In terms of the channel representation $\hat W_{PQ} = \tfrac14\,\mathrm{tr}(P\,WQW^\dagger)$ of the full gate~\cite{gkmr2014}, $c[P,\sigma] = \hat W_{P,\,I\sigma} + \hat W_{P,\,Z\sigma}$ where we used $ \st\sigma \st^\dagger = W( \vert 0 \rangle \langle 0 \vert \otimes \sigma) W^\dagger  $ since the ancilla is initialised in $\vert 0 \rangle$. The PTM is the part of $\hat W$ that the protocol uses.

Since $W$ commutes with $\Theta$, the time-reversed input gives the time-reversed output, $W\,\Theta\rho\Theta^{-1}W^\dagger = \Theta\,(W\rho W^\dagger)\,\Theta^{-1}$. Each Pauli is either even or odd under $\Theta$, $\Theta^{-1}P\Theta = s_P\,P$ with $s_P = \pm1$: six are
even ($\pauli{\mathds{1}\mathds{1}}$, $\pauli{X\mathds{1}}$, $\pauli{Z\mathds{1}}$, $\pauli{YX}$, $\pauli{YY}$, $\pauli{YZ}$), and the ten odd ones are given in Eq.~\eqref{eq:family}. With $\mathrm{tr}(P\,\Theta A\Theta^{-1}) = [\mathrm{tr}(\Theta^{-1}P\Theta A)]^* = \mathrm{tr}(\Theta^{-1}P\Theta A)$ for Hermitian $A$, the expectation values obey
\begin{equation}
\langle P\rangle(-\vec r) = s_P\,\langle P\rangle(\vec r) \quad \text{for all } \vec r .
\label{eq:parity}
\end{equation}
Inserting Eq.~\eqref{eq:response} on both sides gives
\begin{equation*}
c[P,\mathds{1}] \!-\!\!\! \sum_{\sigma = X,Y,Z} \!\!\!\!c[P,\sigma]\, r_\sigma
= s_P \Big( c[P,\mathds{1}] \!+\!\!\! \sum_{\sigma = X,Y,Z} \!\!\!\!c[P,\sigma]\, r_\sigma \Big).
\end{equation*}
Both sides are affine in $\vec r$, so the constant terms and the coefficients of each $r_\sigma$ must agree separately. For an even $P$ ($s_P = +1$) the linear terms give $c[P,\sigma] = -c[P,\sigma]$, so $c[P,X] = c[P,Y] = c[P,Z] = 0$. For an odd $P$ ($s_P = -1$) the constant terms give
$c[P,\mathds{1}] = -c[P,\mathds{1}] = 0$. So $6 \times 3 + 10 = 28$ of the 64 entries vanish. Besides the constant
$\entry{\mathds{1}\mathds{1}}{\mathds{1}} = 1$, five entries survive in the column $\sigma = I$ and 30 in the
columns $X$, $Y$, $Z$. For example, $\entry{Z\mathds{1}}{\mathds{1}} = 2p - 1$  is the $z$ polarization of the ancilla.

The phases of $\st$ cancel in Eq.~\eqref{eq:table}, and every entry has the form
\begin{equation}
c = \frac{m + n\sqrt2}{\sqrt2^{\,f}}
\label{eq:exact}
\end{equation}
with integers $m, n$ and one exponent $f$ for the whole PTM, chosen minimal. Since Eq.~\eqref{eq:table} is quadratic in $\st$, whose entries carry the factor $1/\sqrt2^{K}$ (Eq.~\eqref{eq:state}), the denominators are about $\sqrt2^{2K}$ and $f \approx 2K$. A PTM is stored as $f$ and 70 integers. The empty circuit gives $f = 0$, with $\entry{Z\mathds{1}}{\mathds{1}} = 1$, $\entry{\mathds{1}X}{X} = \entry{\mathds{1}Y}{Y} = \entry{\mathds{1}Z}{Z} = 1$, $\entry{ZX}{X} = \entry{ZY}{Y} = \entry{ZZ}{Z} = 1$, and all other entries 0.

\subsection{Exact synthesis via iterative-deepening A$^{*}$ search}
\label{sec:search}
A move $U = \exp(-i\theta Q)$ acts on the output side only, $c[P,\sigma] \to c[U^\dagger P U,\sigma]$ and a PTM entry whose $P$ commutes with $Q$ is unchanged. If $P$ anticommutes with $Q$, it precesses by the angle $2\theta$ into $P' = \pm iQP$. For a $T$ move around $Q$ we then obtain
\begin{equation}
c'[P,\sigma] = \frac{c[P,\sigma] + s\, c[P',\sigma]}{\sqrt2},
\label{eq:rotation}
\end{equation}
where $iQP = s\,P'$ with $s = \pm1$. For each axis we find that 20 entries turn by $45^\circ$ in ten pairs and 15 stay fixed. A Clifford move turns the pairs by $90^\circ$, which only swaps entries and flips signs.

In the integers of Eq.~\eqref{eq:exact}, a $T$ move takes a few additions. Every entry is put over $\sqrt2^{\,f+1}$ so that a rotated entry gets $(m_P + s\,m_{P'},\, n_P + s\,n_{P'})$, and an untouched entry $(m, n)$ becomes $(2n, m)$. Then, while every first integer $M$ is even, a factor $\sqrt2$ cancels from all numerators, $(M, N) \to (N, M/2)$, and the exponent drops by one.

The empty circuit has $f = 0$, Clifford moves leave $f$ unchanged, and a $T$ move changes $f$ by at most one. A PTM with exponent $f$ therefore needs at least $f$ $T$ gates, as in single-qubit synthesis~\cite{kmm2013}. There are ten choices for a $T$ move (one for each element of~\eqref{eq:family}), each producing one child PTM. The denominator exponent of each of the ten children follows from the parities of the stored integers, without building the child: A child has $f + 1 - k$, where $k \le 2$ factors $\sqrt2$ cancel ($k$ cannot exceed 2 because the step back is again a $T$ move). One factor cancels if no rotated pair mixes an odd and an even $m$. A second factor cancels if, in addition, the two $n$ of every rotated pair have equal parity and every untouched $m$ is even. We can thus order the children by their exponents at the cost of a few parity comparisons. 

Clifford moves alone reach 240 PTMs, which a breadth-first search lists. All have $f = 0$. The search runs backwards: it walks from the target PTM to one of the 240 PTMs and reads the walk in reverse. We use an iterative-deepening A$^*$ (IDA$^*$) search~\cite{korf1985} with budgets $r = f, f+2, f+4, \dots$ $T$ moves\footnote{A $T$ move changes $f$ by at most one, however, in 30\,000 random moves $f$ changed by exactly one every time, so $f$ and the $T$-count have empirically the same parity. We use this, but have not proved it.}. At each PTM it stops if the PTM is one of the 240; otherwise it visits the children whose exponent is at most $r - 1$ (lowest first), and records PTMs that failed together with the budget they had left. Only the ten moves $\Tm{+}{Q}$ are needed, because $\Tm{-}{Q}$ is $\Tm{+}{Q}$ followed by a Clifford move. 

A budget that runs to the end without success excludes every family circuit with that $T$-count, so the first success is $T$-optimal within the family. At budget $f$ the walk goes straight downhill and takes only microseconds; each further step of 2 allows one uphill move and multiplies the work. The circuit is the Clifford word of the final PTM followed by the inverted walk. 

For each candidate point $(a,b)$ we perform the IDA$^*$ search for different completions $(c,d)$ provided the bound $f/p$ of the completion $(c,d)$ allows to reach below the current best solution. 
A successful search always yields a $T$-optimal circuit among the family circuits that prepare the chosen protocol state. However, this does not rule out other completions with a better $T$-count unless $f=\fcol$ and the $T$-count reaches the bound $n_T=f$ since $n_T \geq f \geq \fcol$. In our benchmark, the selected protocol has $n_T = f$ in 98.6\% and $n_T = \fcol$ in 34.7\% of the 2\,900 pairs of target and precision from $\varepsilon = 10^{-1}$ to $10^{-8}$.

%---------------------------------------------------------------------------
\section{Results}
\label{sec:results}

\begin{figure}[tbp]
\centering
\includegraphics[width=\columnwidth]{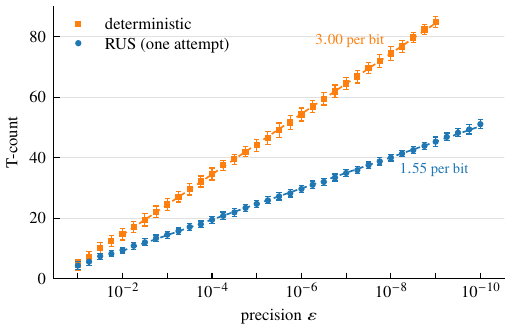}
\caption{Mean $T$-count of one RUS attempt (circles, $p_{\min} = 0.9$) and of deterministic Clifford$+T$ synthesis with QuickSynth~\cite{quicksynth} at the same accuracy (squares), for 100 random targets per quarter decade; error bars give the standard deviation over the targets. Dashed lines are least-squares fits from $\varepsilon = 10^{-2}$ on against $\log_2(1/\varepsilon)$, the bits of precision.}
\label{fig:tcount}
\end{figure}

Fig.~\ref{fig:tcount} displays synthesis results of 100 Haar-random targets at every quarter decade from $\varepsilon = 10^{-1}$ to $10^{-10}$ with $p_{\min} = 0.9$. For comparison, we use QuickSynth~\cite{quicksynth} to compile the same targets using ancilla-free deterministic Clifford$+T$ synthesis.

From $\varepsilon = 10^{-2}$ on, the mean $T$-count of one attempt grows by $1.547 \pm 0.003$ per bit of precision, against $3.004 \pm 0.005$ for deterministic synthesis. At $10^{-8}$ one attempt needs 40.0 $T$ gates while deterministic synthesis requires 74.4. Only at $\varepsilon =0.1$ are the two about equal. The results are in accordance with the theoretical point count estimates outlined in Sec.~\ref{sec:lattice} which predict a scaling of $n_T \simeq \frac{3}{2}\log_2(1/\varepsilon)$ for a single-attempt versus $n_T \simeq 3\log_2(1/\varepsilon)$ for deterministic synthesis.

\subsection{Retries and fallback}
An attempt fails with probability $q = 1 - p$, on average 1.5-3.4\% on the benchmark. Note that the true failure rate is lower than $1 -p_{\mathrm{min}}$ just because most solutions will have $p>p_{\mathrm{min}}$. The failure gate $F$ is known, so the gate still owed is $VF^\dagger$. Retries compile a chain of protocols for $VF_0^\dagger$, $VF_0^\dagger F_1^\dagger$, and so on, ahead of time, with expected $T$-count
\begin{equation}
E[n_T] = n_{T,0} + q_0\,n_{T,1} + q_0 q_1\,n_{T,2} + \dots
\label{eq:eretry}
\end{equation}
A \emph{fallback} applies a deterministic circuit for $VF_0^\dagger$ after the first failure~\cite{brs2015}, so
\begin{equation}
E_{\mathrm{fb}}[n_T] = n_{T,0} + q_0\,n_{T,\mathrm{det}}.
\label{eq:efb}
\end{equation}

\begin{figure}[tbp]
\centering
\includegraphics[width=\columnwidth]{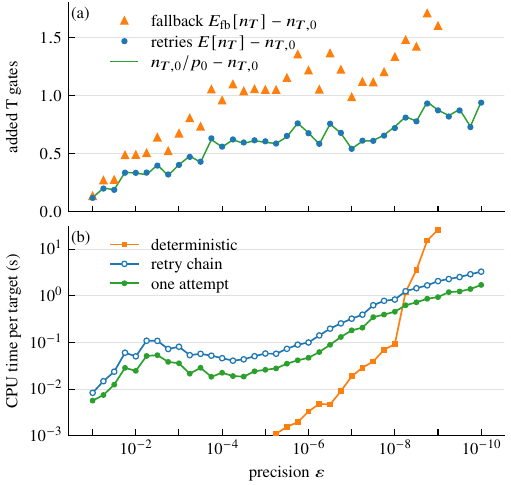}
\caption{Cost of failures and CPU runtime for the targets of Fig.~\ref{fig:tcount} ($p_\mathrm{min}=0.9$). (a)~$T$ gates that failures add to one attempt: with retries, Eq.~\eqref{eq:eretry} (circles), and with a deterministic fallback, Eq.~\eqref{eq:efb} (triangles, down to $\varepsilon=10^{-9}$). The line is the common estimate $n_{T,0}/p_0$. (b)~Mean CPU time per target on one core of an Apple M2: one attempt, the chain of retries compiled ahead of time, and deterministic synthesis (where above 1~ms) obtained using QuickSynth~\cite{quicksynth}.}
\label{fig:failures}
\end{figure}

Figure~\ref{fig:failures}(a) shows the overheads. The series of targets in Eq.~\eqref{eq:eretry} is truncated at the term where the probability of reaching the next attempt falls below $10^{-3}$. Each failure target $VF_0^\dagger$ is synthesised deterministically down to $\varepsilon =10^{-9}$. From $\varepsilon =10^{-2}$ on, retries add 0.32 to 0.94 $T$ gates on average. The estimate $n_{T,0}/p_0$ matches $E[n_T]$ within $\pm0.02$ on average. The fallback adds 0.49 to 1.71 $T$ gates down to $\varepsilon=10^{-9}$, because a failure costs about twice an attempt; retries are cheaper at every precision. The expected $T$-count grows by $1.566 \pm 0.002$ per bit with retries and $1.572 \pm 0.003$ with the fallback, against 1.547 for one attempt.

Figure~\ref{fig:failures}(b) shows the runtime on one core of an Apple M2. One attempt takes 0.05s per target at $\varepsilon= 10^{-6}$, 0.46s at $\varepsilon= 10^{-8}$, and 1.71s at $\varepsilon=10^{-10}$; a precompiled chain takes about twice as long. Most of the growth comes from screening completions: in our benchmarks around half of the CPU time is used for the norm completions.  For each completion we run the exact synthesis  search of Sec.~\ref{sec:search}  if the bound $f/p$ allows to reach below the current best solution. For example, at $\varepsilon=10^{-8}$ this amounts to 70\,609 searches (on average) per target. However, most of these searches stop after a few nodes, because they are limited to $T$-counts that would improve on the current best. 

Deterministic synthesis is faster down to $10^{-8}$, where it takes 0.09s, but needs 26s at $\varepsilon = 10^{-9}$. The worse scaling of the deterministic runtime is directly linked to the scaling of $n_T$ since the deterministic synthesis has to reach out to higher scales $K$ to find solutions where each scale multiplies the number of lattice points per volume unit by 16.

\subsection{The success floor}
\label{sec:floor}

Both overheads are the failure rate times the cost $C$ of what follows a failure. A floor $p_{\min} = 1 - q$ shrinks the count of Eq.~\eqref{eq:ncone} by $1 - p_{\min}^2 \approx 2q$. The first solutions can be expected when the count $N_{\mathrm{cone}}$ is of order 1. Since $N_{\mathrm{cone}} \propto q$, this yields the expected $T$-count
\begin{equation}
E[n_T](q, \varepsilon) \approx \tfrac32\log_2(1/\varepsilon) + \tfrac12\log_2(1/(2q)) + qC.
\label{eq:success_floor}
\end{equation}
Eq.~\eqref{eq:success_floor} has a minimum at $q^* = 1/(2\ln(2)\; C)$, where the last two terms add up to $\tfrac12\log_2 (\ln(2) C) + 1/(2\ln(2))$. Since $C$ grows $\propto\log_2(1/\varepsilon)$, the best failure rate keeps the overhead at $\tfrac12\log_2\log_2(1/\varepsilon)$, and the slope $\tfrac32$ survives failures. If the search took points at the floor, $q$ would be $1 - p_{\min}$, and the fallback would call for the rising floor $p_{\min} = 1 - 1/(4\log_2(1/\varepsilon))$. In practice, most failure rates are smaller than $1-p_{\min}$ and to find the minimum, $p_{\min}$ needs to be tuned such that the empirical failure rate is close to $q^*$.  

\begin{figure}[tbp]
\centering
\includegraphics[width=\columnwidth]{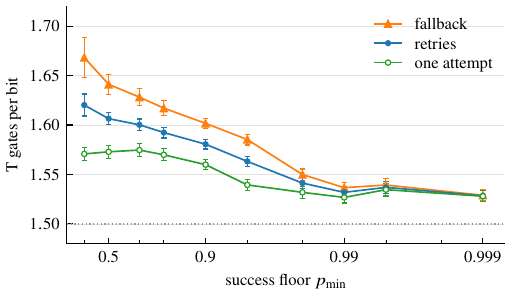}
\caption{Slope of the $T$-count per bit of precision against the success floor $p_{\min}$, fitted at $\varepsilon = 10^{-2}, 10^{-4}, \dots, 10^{-10}$ on the 100 targets: one attempt (open circles), the expected $T$-count with retries (dots), and with a deterministic fallback, estimated as $T + q\,T_{\mathrm{det}}$ (triangles). Error bars give the standard deviation over 400 bootstrap resamples of the targets. The dotted line is $\tfrac32$; deterministic synthesis has 3.00.}
\label{fig:floor}
\end{figure}

To this end, we scan over different fixed floors as a function of $\varepsilon$. Fig.~\ref{fig:floor} displays the result for 100 targets at $\varepsilon = 10^{-2}, 10^{-4}, \dots, 10^{-10}$ with ten fixed floors. Raising the floor lowers the slope: with retries from 1.62 per bit at $p_{\min} = 1/4$ to 1.53 at 0.99, and with the fallback from 1.67 to 1.54. Two effects add up. Failures become rare, so the overheads $qC$ no longer add to the slope. And at floors up to 0.9 the failure rate falls 2- to 3-fold from $\varepsilon=10^{-2}$ to $\varepsilon=10^{-10}$. We compare this against a rising floor, which has the fastest falling failure rate but a slope of 1.58 per bit in the range of $p_\mathrm{min}$ from $0.9624$-$0.9925$.

The slope is not the whole cost, because a high floor raises every attempt by $\tfrac12\log_2(1/(2q))$. For example, at $10^{-10}$ one attempt needs 51.1 $T$ gates at $p_{\min} = 0.9$ and 54.2 at $p_{\min} = 0.999$. The cheapest floor balances the two terms. With retries, it is $p_\mathrm{min} \simeq 0.9$ from $10^{-4}$ to $10^{-8}$ and $0.95$ at $10^{-10}$, with an empirical failure rate of $q = 1.6$--$2.8\%$. With the fallback, a failure costs more, so the cheapest floor is higher: it rises from $p_\mathrm{min} = 0.9$ at $10^{-4}$ to $0.98$ at $10^{-8}$ and $10^{-10}$. Overall, retries at their cheapest floor are the cheapest option at every precision (on average about 0.4 to 0.5 fewer than the fallback at its cheapest floor). The rising floor sets $1 - p_{\min}$ instead of $q$ to the best rate, so it fails too rarely: at $10^{-10}$ it costs 0.7 $T$ gates more than the cheapest floor with retries and 0.3 more with the fallback. 

\subsection{Mixing}
\label{sec:mixing}

Mixing protocols at random halves the $T$-count once more~\cite{hastings2016,campbell2017}. Let us split the unit vector $g_j = u_j/|u_j|$ of success gate $j$ (Sec.~\ref{sec:lattice}) into its part along the target 4-vector $v$ and the error vector $e_j$ perpendicular to it,
\begin{equation}
g_j = \cos\phi_j\,v + e_j, \qquad e_j\cdot v = 0,
\label{eq:errvec}
\end{equation}
so that $|e_j| = \sin\phi_j = d_j$. All $e_j$ lie in the three directions perpendicular to $v$. If gate $j$ is applied with probability $w_j$ and the first-order errors cancel, $\sum_j w_j\cos(\phi_j)\,e_j = 0$, what remains is $V$ followed by a Pauli-like channel of weight $\lambda = \sum_j w_j d_j^2$. Hence, the second order bounds the distance of the mixture and protocols at $\sqrt\varepsilon$ suffice. As a consequence, by Eq.~\eqref{eq:ncone} $n_T \approx \tfrac34\log_2(1/\varepsilon)$. Deterministic synthesis halves in the same way~\cite{msa2025}, so the factor of two between the methods survives. In an RUS circuit the mixture is taken over the points obtained from the lattice search (after completion). Protocol $j$ then runs with probability proportional to $w_j/p_j$, and with retries the expected $T$-count $\sum_j w_j\, n_{T,j}/p_j$ is linear in $w$. This allows to formulate a linear program to find the cheapest mixture: $\mathrm{minimise}~ \sum_j w_j \cdot n_{T,j}/p_j $ subject to $\sum_j w_j = 1$, $\sum_j w_j \cos(\phi_j) e_j = 0 $ for all three directions perpendicular to $v$, $\sum_j w_j d_j^2  \leq \varepsilon $ and $ w_j \geq 0$. There are five constraints that couple all the weights. This bounds the number of protocols the mixture uses to at most five (with the remaining weights set to zero).

\begin{figure}[tbp]
\centering
\includegraphics[width=\columnwidth]{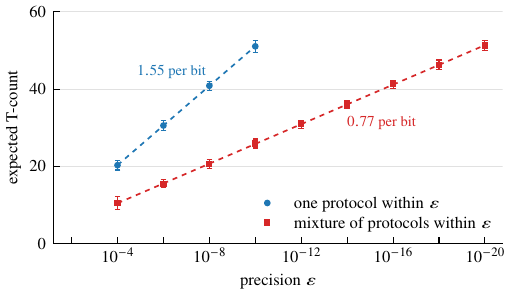}
\caption{Expected $T$-count with retries, $f/p$, of the cheapest protocol within $\varepsilon$ (circles) and of the cheapest mixture of protocols within $\varepsilon$ (squares), for 100 random targets; error bars give the standard deviation over the targets.}
\label{fig:mixing}
\end{figure}

Fig.~\ref{fig:mixing} displays results for mixing with 100 targets at $\varepsilon = 10^{-4}, 10^{-6}, \dots, 10^{-20}$. The search ran at precision $2\sqrt\varepsilon$ and gave each point the bound $f$ of the best of 24 completions. Note that the linear program can be infeasible in some cases (for example when all solutions obtained within $\sqrt{\varepsilon}$ do not surround the target or the $\varepsilon$ error budget cannot be satisfied). In the benchmark, the linear program used the costs $f/p$ instead of $n_T/p$. This works because the $T$-count is bounded from below by $f$ which is almost always reached in practice. The linear program found a mixture for 898 of the 900 pairs of the 100 targets at different precision $\varepsilon$. A mixture costs what the cheapest single point within $\sqrt\varepsilon$ costs, plus 0.1 to 0.4 $T$ gates on average, and grows as $(0.770 \pm 0.002) \log_2(1/\varepsilon)$ (Fig.~\ref{fig:mixing}). 95\% of the obtained mixtures mix five protocols and a single attempt of a mixture fails (and is retried) with probability 2.0 to 3.9\% on average.

\section{Conclusion}
\label{sec:conclusion}

We have synthesised arbitrary single-qubit unitaries directly into RUS circuits using Clifford$+T$ gates and with one ancilla. Dropping the requirement $p = 1$ replaces the cap of deterministic synthesis by a cone of admissible points, which halves the scale of the first solutions and hence the $T$-count per bit. We obtain a scaling of $1.55 \log_2(1/\varepsilon)$ for one attempt against $3.00 \log_2(1/\varepsilon)$ for deterministic synthesis. Including retries and fallback the scaling prefactors change only mildly to 1.57. The best result is obtained using RUS with fixed $p_\mathrm{min} = 0.9$. Mixing then halves the costs once more and leads to a prefactor of 0.77. For each of these approaches our algorithm roughly halves the required $T$-count for arbitrary single-qubit unitary synthesis.

\begin{acknowledgments}
We thank Riccardo Valencia-Tortora and Gerald Fux for helpful discussions. This research was funded in part by the Austrian Science Fund (FWF) under Grant-DOI 10.55776/F71 as well as by the Austrian Research Promotion Agency and by the Future Austria Fund (FFG Project No. FO999944240, Seal of Excellence 2026). Parts of this work were carried out with the use of Claude Opus~5.5 (Anthropic), used through Claude Code. The authors checked and verified all results and take full responsibility for them.
\end{acknowledgments}

\end{document}